\documentclass[%
 reprint,
 amsmath,amssymb,
 aps,
aps,prx,
]{revtex4-2}

\usepackage{graphicx} 
\usepackage{dcolumn}  
\usepackage{bm}       
\usepackage{verbatim} 
\usepackage{gensymb}
\usepackage{lineno}   
\usepackage{soul}     %
\usepackage{color}
\usepackage{textcomp}
\usepackage{CJK}

\begin{document}

\preprint{APS/123-QED}

\title{Passive acoustic tracking of a unmanned underwater vehicle (UUV) with lake experiment demonstration }

\author{Shiqiang Ye}
\affiliation{State Key Laboratory of Ocean Engineering, School of Ocean and Civil Engineering, Shanghai Jiao Tong University, Shanghai, 200240, China}%
\author{Yuhao Rong}
\affiliation{State Key Laboratory of Ocean Engineering, School of Ocean and Civil Engineering, Shanghai Jiao Tong University, Shanghai, 200240, China}
\author{Yuehaiqin Wang}
\affiliation{State Key Laboratory of Ocean Engineering, School of Ocean and Civil Engineering, Shanghai Jiao Tong University, Shanghai, 200240, China}
\author{Liwei Chen}
\affiliation{State Key Laboratory of Ocean Engineering, School of Ocean and Civil Engineering, Shanghai Jiao Tong University, Shanghai, 200240, China}
\author{Yang Liu}
\affiliation{State Key Laboratory of Ocean Engineering, School of Ocean and Civil Engineering, Shanghai Jiao Tong University, Shanghai, 200240, China}

\author{Hongdong Wang}
\affiliation{State Key Laboratory of Ocean Engineering, School of Ocean and Civil Engineering, Shanghai Jiao Tong University, Shanghai, 200240, China}
\affiliation{Key Laboratory of Marine Intelligent Equipment and System, Ministry of Education, China}%

\author{Zhixiong Gong}%
\email{Corresponding author: zhixiong.gong@sjtu.edu.cn; URL: https://en.naoce.sjtu.edu.cn/teachers/GongZhixiong.html}
\affiliation{State Key Laboratory of Ocean Engineering, School of Ocean and Civil Engineering, Shanghai Jiao Tong University, Shanghai, 200240, China}
\affiliation{Key Laboratory of Marine Intelligent Equipment and System, Ministry of Education, China}%

\date{\today}

\begin{abstract}
Unmanned underwater vehicles (UUVs) are increasingly important for ocean observation, environmental monitoring, and underwater infrastructure inspection. Their weak radiated noise makes passive detection challenging: low-frequency propeller and mechanical noise can be reduced through quieting measures, whereas high-frequency tonal noise associated with the pulse-width modulation (PWM) switching frequency of brushless direct current (BLDC) motors is difficult to suppress. Previous studies have demonstrated passive tracking based on the motor acoustic signature, but Doppler-based range-rate estimation requires a priori knowledge of the switching frequency. Here, we propose a passive acoustic tracking framework using a seven-element uniform horizontal linear array with inter-element spacing satisfying the half-wavelength criterion, without requiring precise a priori knowledge of the switching frequency or Doppler-shift measurements. Spectral-line and energy detection identify the PWM frequency band; Steered Response Power with Phase Transform (SRP-PHAT) estimates the direction of arrival (DOA), while sideband spacing and a calibrated RPM-speed model estimate UUV speed. The estimated DOA and speed are integrated into a Constant Velocity-Constant Turn Rate (CV-CT) model with an Unscented Kalman Filter (UKF) for trajectory reconstruction. A shallow-water lake experiment conducted in Moganshan, Zhejiang Province, demonstrates continuous trajectory tracking and reliable speed estimation, while indicating that DOA estimation errors remain the principal limitation on tracking accuracy.
\end{abstract}

\pacs{Valid PACS appear here}
\maketitle

\section{Introduction}

Unmanned Underwater Vehicles (UUVs) are untethered, self-propelled platforms capable of autonomous or remotely supervised operation. They provide a cost-effective and flexible means of ocean exploration, substantially reducing reliance on conventional ship-based and diver-based operations. In marine geology, UUVs equipped with a multibeam echosounder and a sub-bottom profiler deliver seafloor mapping resolution orders of magnitude higher than conventional shipborne systems  \cite{WYNN2014451}. For oceanographic studies, UUVs have been used for spectral classification to distinguish convection from internal waves based on flow velocity measurements, as well as for autonomous detection and tracking of thermoclines using adaptive sampling strategies  \cite{von2024detection,972115}. In the offshore energy sector, UUVs have become instrumental in inspection, maintenance, and repair operations for subsea infrastructure, performing tasks including visual inspection, cathodic potential measurement, biofouling cleaning, and valve actuation  \cite{LARSEN2026105365}. Collaborative operation has also been demonstrated, where two long-range UUVs—one carrying a water sampler and the other a microscope—achieved coordinated sampling and imaging of a phytoplankton community via acoustic tracking and inter-vehicle messaging  \cite{https://doi.org/10.1002/rob.70119}. Beyond the aforementioned applications, UUVs have also been applied to environmental monitoring tasks including real-time detection and geolocalization of natural gas seeps and through-the-sensor sub-bottom imaging using self-noise  \cite{BRESCIANI2024105864,10.1121/10.0035420}. The broad utility of UUVs across oceanographic research, infrastructure inspection, and environmental monitoring has been well documented. However, the exceptionally low acoustic signature of these vehicles---often substantially lower than that of conventional surface vessels---renders them inherently difficult to detect with traditional sonar systems  \cite{10.1006/jmsc.2001.1120, 10.1063/5.0083951}. This low observability, which will facilitates covert reconnaissance, persistent surveillance, and potentially offensive operations in harbors and coastal waterways, poses a significant challenge to maritime security. Consequently, there is a growing need for advanced shore-based passive acoustic sensing capabilities to enable reliable UUV detection, tracking, and classification in complex littoral environments.

The self-noise of a submerged vehicle generally consists of mechanical noise, propeller noise, and broadband cavitation noise  \cite{SMITH2022112863,liu2025noise}. However, for a slowly cruising UUV, these low-frequency components are substantially attenuated, causing conventional passive tracking methods that rely on low-frequency propeller-related spectral lines to fail. In contrast, the brushless direct current (BLDC) motor emits a unique and persistent high-frequency motor acoustic signature around the PWM switching frequency, which is difficult to avoid through conventional passive measures  \cite{857968,lee2008noise,1614128}. Previous numerical and experimental studies have shown that PWM harmonics generate radial electromagnetic forces in electric motors, which excite structural vibration and consequently produce pronounced tonal noise around the switching frequency and its harmonics  \cite{lee2008noise,6349909,8386687}. This feature offers a highly stable and observable acoustic signature for passive tracking.

The passive acoustic detection, classification, localization, and tracking (DCLT) of UUVs has been a subject of growing research interest. Early studies primarily focused on the low to mid-frequency bands (100 Hz -- 10 kHz), where comprehensive characterizations revealed that the propulsion system constitutes the dominant noise source, providing a fundamental physical basis for passive detection  \cite{10.1121/1.3492795}. Building upon this acoustic foundation, narrowband beamforming at the 1065 Hz spectral line has demonstrated remarkable accuracy in estimating the bearing of an underway UUV \cite{10.1121/1.4754419}. To further understand the underlying acoustic mechanisms, structural vibration analyses conducted in the sub-1 kHz range have provided essential insights into the transmission paths from onboard motors to the hull, thereby establishing the coupling mechanisms between internal noise and the surrounding water  \cite{cuschieri2000characterizing}. Moreover, to improve the overall signal-to-noise ratio in acoustic observation, low-frequency flow noise in the 0--500 Hz band has been effectively mitigated through biomimetic surface designs, achieving a noise reduction of approximately 5 dB  \cite{cheng2024simulation}. Notably, in the context of active detection, the potential of UUVs as active sonar platforms has also been explored, with the feasibility of continuous high-duty-cycle transmission and reception being demonstrated for resolving target returns in shallow water  \cite{10.1121/1.5088029}.

The PWM switching-frequency band of the BLDC motor offers a promising alternative for passive detection, as its acoustic signature exhibits distinct sideband characteristics. Specifically, the sideband spacing is determined by the number of permanent magnetic poles and the shaft rotation frequency. Since the number of poles is known a priori, this spacing enables the estimation of the shaft rotation frequency and, through an RPM-speed model, the UUV speed  \cite{8559305,railey2020acoustic}. Building upon these speed estimation methods, subsequent research has employed line arrays to estimate the bearing of UUVs, and estimated the range rate via Doppler measurements on the premise that the switching frequency serves as prior knowledge, thereby achieving passive tracking by integrating these three observables  \cite{10.1121/10.0009568}. However, the reliance on the switching frequency as prior information remains questionable, especially when the database is insufficient or the vehicle type is unknown. A novel method that does not strictly depend on a priori knowledge of the switching frequency has been proposed to solve the above limitation, and has been extended to distributed detection architectures for wide-area underwater monitoring  \cite{10.3389/fmars.2022.1019385}.

Despite these advancements, several challenges are still remaining. In the PWM switching-frequency band, strictly satisfying the half-wavelength array spacing requirement poses practical difficulties due to the extremely short wavelengths, potentially introducing spatial aliasing and grating lobes  \cite{10.1121/10.0009568}. Additionally, distributed single-hydrophone configurations typically require relatively long observation periods to determine the node entry and exit states, which is necessary for retrieving the original switching frequency, thereby hindering real-time trajectory tracking  \cite{10.3389/fmars.2022.1019385}. These considerations highlight the necessity of developing a robust framework that strictly adheres to the half-wavelength spacing criterion to avoid spatial aliasing and grating lobes, while minimizing the dependence on a priori knowledge and supporting continuous tracking.

In this work, a passive acoustic tracking framework for UUVs is proposed by exploiting the high-frequency motor acoustic signature of the BLDC propulsion system. The proposed framework integrates Steered Response Power (SRP) based direction of arrival (DOA) estimation, sideband-based speed estimation, and a Constant Velocity-Constant Turn Rate (CV-CT) model with Unscented Kalman Filter (UKF) for trajectory reconstruction. The methodology is described in Sec.~\ref{sec:Methods}. Specifically, the experimental setup and data acquisition are introduced in Subsec.~\ref{Lake Experiment Setup}, followed by the DOA and speed estimation based on the acoustic array data analysis in Subsec.~\ref{Acoustic Array Data Analysis}, and the CV-CT model with UKF implementation in Subsec.~\ref{State Estimation and Tracking Model}. The effectiveness of the proposed method is validated through field experiments, and the corresponding results are presented in Sec.~\ref{sec:radforce}. The acoustic measurement results are analyzed in Subsec.~\ref{Acoustic Feature Analysis}, the DOA estimation performance is evaluated in Subsec.~\ref{DOA Estimation}, and the speed estimation results are demonstrated in Subsec.~\ref{Speed Estimation}. Finally, the trajectory tracking performance and the limitations are discussed in Subsec.~\ref{Trajectory Estimation} and Sec.~\ref{sec:conclusion}, respectively.
\section{Methods}
\label{sec:Methods}
\subsection{Lake Experiment Setup}
\label{Lake Experiment Setup} 
\begin{figure}
	\centering
		\includegraphics[width=0.5\textwidth]{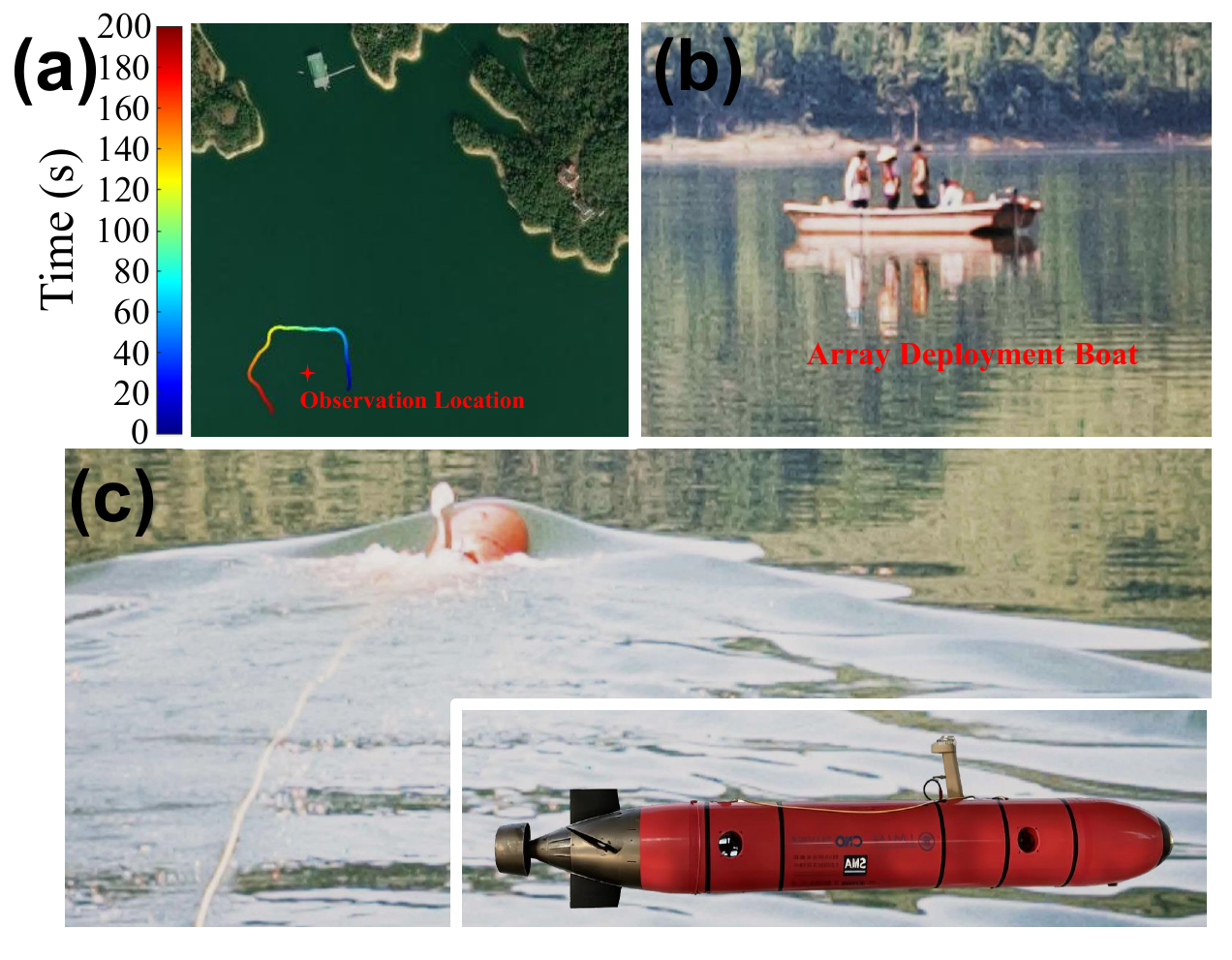}
	\caption{Experimental setup for the UUV tracking trial in a lake environment. (a) The satellite map of the test site. The color bar indicates the UUV's trajectory over a 200 s observation period with the red cross symbol marking the observation location of the stationary acoustic array. (b) Photograph of the boat positioned at the observation location shown in (a), serving as a platform for fixing the stationary hydrophone array. (c) Photograph of the UUV operating at the water surface with the inset showing a close-up view of the vehicle's structure.}
	\label{lake environment}
\end{figure}

To achieve passive tracking of a UUV using the switching frequency of a BLDC motor, a lake experiment was conducted at Moganshan, Zhejiang province, China in May 2026. An overview of the experimental site and the UUV with the diameter of 533 mm employed in this trial is presented in Fig.~\ref{lake environment}. The pre-planned route consisted of several straight-line segments with turning maneuvers in between, circling the array deployment boat with an operating depth of 5 m and a total duration of approximately 200 s. Specifically, the vehicle traveled at a speed of 3 knots during the 0--51 s interval, followed by 4 knots during the 52--112 s interval, and 5 knots during the 113--153 s interval. Finally, the vehicle maintained a speed of 5 knots from 154 s to 200 s. The detailed trajectory is depicted in Fig.~\ref{lake environment}(a).

\begin{figure}
	\centering
		\includegraphics[width=0.5\textwidth]{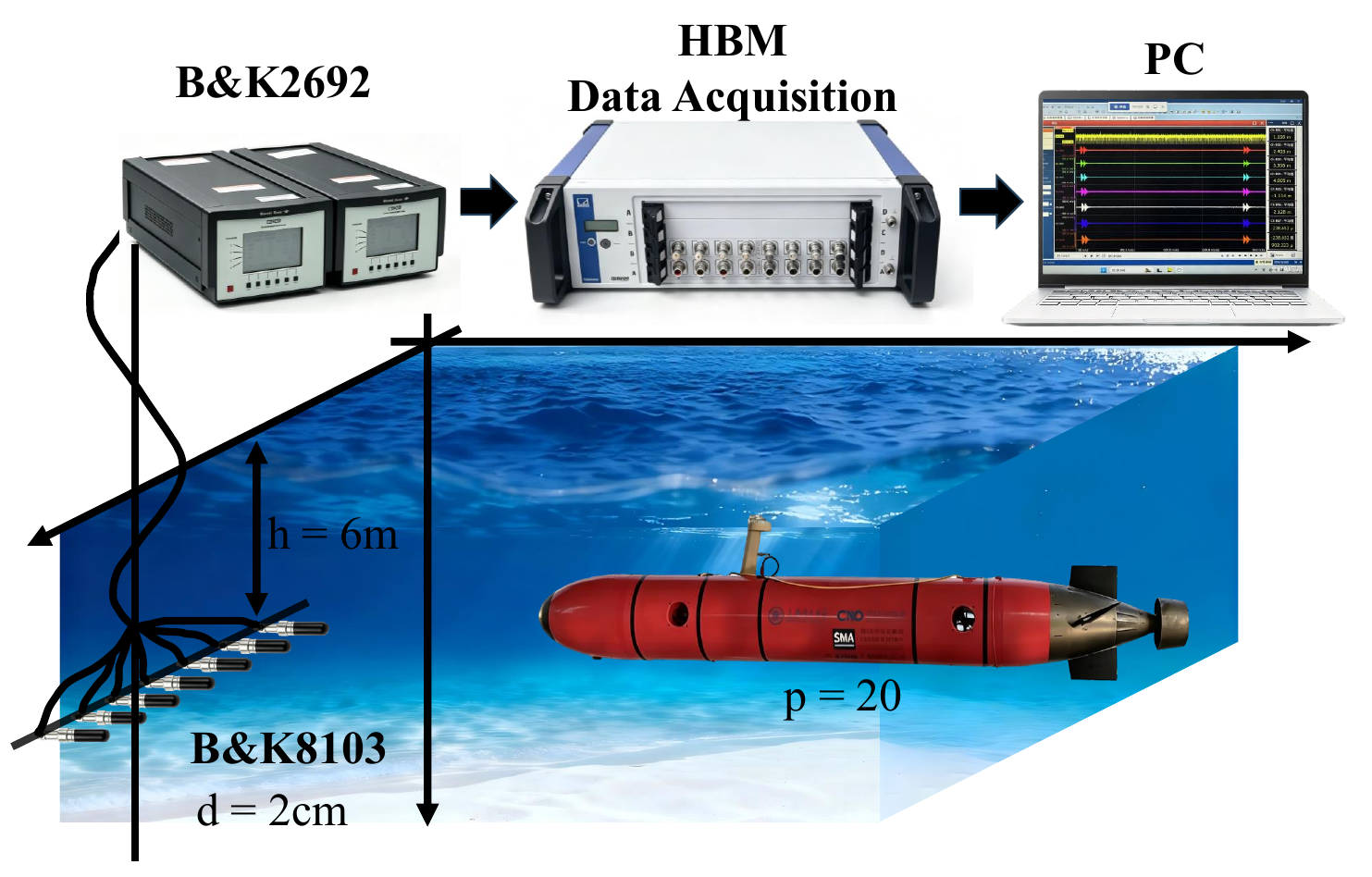}
	\caption{Schematic of the line array and the subsequent signal acquisition system. The system comprises a 7-element linear hydrophone array (B\&K 8103) with an element spacing of \(d = 2\)~cm (\(d \le \lambda/2\), where the wavelength \(\lambda = c/f = 1500\text{ m/s} / 20\text{ kHz} \approx 7.5\text{ cm}\).), deployed at a water depth of \(h = 6\)~m. $c$ is the sound speed and $f$ is the frequency.
    The UUV (\(p = 20\), the number of permanent magnetic poles in the motor) is deployed in the same water region. The analog signals acquired by the hydrophones are amplified by a multi-channel charge amplifier (B\&K 2692) and then digitized and recorded by a data acquisition system (HBM).}
	\label{signal acquisition system}
\end{figure}

The schematic of the array and the subsequent signal acquisition system is shown in Fig.~\ref{signal acquisition system}. A hydrophone array comprising seven B\&K-8103 hydrophones (with a sensitivity of --180 dB re 1V/\(\mu\)Pa) was deployed in the center of the lake, at a depth close to the mean water depth of the lake. Consistent with the a priori knowledge that the PWM switching frequency resides in the vicinity of 20 kHz, the inter-element spacing was set to 2 cm to satisfy the spatial Nyquist sampling criterion. This constraint requires the array elements to be spaced at no greater than half the acoustic wavelength, thereby preventing the occurrence of spatial aliasing in the beamforming results \cite{van2002optimum}. The analog signals acquired by the hydrophone array were then fed into a multichannel B\&K 2692 charge amplifier for conditioning and weak-signal amplification. Subsequent digitization and archival were performed using an HBM data acquisition system at a sampling rate of 500 kHz, with a laptop facilitating real-time waveform visualization and data logging. The laptop, along with the amplifier and acquisition units, was housed on the array deployment boat.
\\

\subsection{Acoustic Array Data Analysis}
\label{Acoustic Array Data Analysis} 

To passively localize and track the UUV, it is essential to first estimate the DOA of the acoustic source. Given that the hydrophone array was deployed with an inter-element spacing of \(d = 2\) cm, which strictly satisfies the half-wavelength constraint (\(d \le \lambda/2\), where \(\lambda = c/f = 1500\text{ m/s} / 20\text{ kHz} \approx 7.5\text{ cm}\)), spatial aliasing is theoretically prevented. However, conventional beamforming (CBF) is strictly constrained by the array aperture. Although the 2 cm spacing satisfies the anti-aliasing condition, it also results in a very limited array aperture (due to our limited channels of our B$\&$K2692) with a broad main lobe and insufficient angular resolution \cite{van2002optimum}. Consequently, CBF fails to provide effective direction finding. Therefore, to address this limitation while fully exploiting the acoustic data from all array elements, the Steered Response Power (SRP) method is adopted in this work to achieve a more accurate estimation \cite{dibiase2001robust}.

To ensure the robustness of the time-delay measurements, the acoustic signature of the motor is first exploited. Specifically, a combination of spectral-line detection and energy detection is performed to obtain the approximate location of the Pulse Width Modulation (PWM) switching frequency (\(f_{\text{pwm}}\)), and the received signals are band-pass filtered around this frequency band. Under this narrowband filtering framework, the Generalized Cross-Correlation with Phase Transform (GCC-PHAT) weighting is applied  \cite{1162830}. 

Mathematically, the PHAT weighting function is defined as:
\begin{equation}
\Phi^{\text{PHAT}}(f) = \frac{1}{|S_{12}(f)|} = \frac{1}{|X_1(f) X_2^*(f)|},
\end{equation}
where \(X_1(f)\) and \(X_2(f)\) denote the frequency spectra of the signals received by the sensor pair, and \(S_{12}(f)\) is the cross-power spectrum with $f$ denoting the frequency. Consequently, the cross-correlation function with PHAT weighting is expressed as:

\begin{equation}
R_{12}^{\mathrm{PHAT}}[\ell]
=
\frac{1}{F}
\sum_{q=0}^{F-1}
\frac{X_1[q]X_2^*[q]}
{\left|X_1[q]X_2^*[q]\right|}
e^{j\frac{2\pi q\ell}{F}}.
\label{eq:gcc_phat}
\end{equation}

where $F$ is the DFT length, $q$ denotes the discrete frequency-bin index, and $\ell$ represents the discrete time-lag index in samples. The core principle of this method is to perform spectrum amplitude normalization on the cross-power spectrum, thereby retaining only the phase information and effectively suppressing the amplitude modulation effect of ambient noise. Consequently, this normalization significantly sharpens the correlation peak, which provides a precise estimate of the time difference of arrival (TDOA) between the hydrophone pair.

The fundamental principle of SRP is to conduct a full-space scan over all candidate steering directions. For a specific fixed steering direction, the expected TDOA between any hydrophone pair is uniquely determined by the array geometry. This process is essentially the inverse problem of the GCC-PHAT estimation: instead of estimating the TDOA from the peak of the correlation function, the SRP method directly utilizes the pre-computed geometric TDOA at the hypothesized direction to evaluate the GCC-PHAT weighted cross-correlation function at that specific delay. By traversing the entire spatial domain and summing these values across all sensor pairs, the candidate direction with the maximum accumulated output power is identified as the estimated source bearing \cite{dibiase2001robust}.

\begin{figure}
	\centering
		\includegraphics[width=0.45\textwidth]{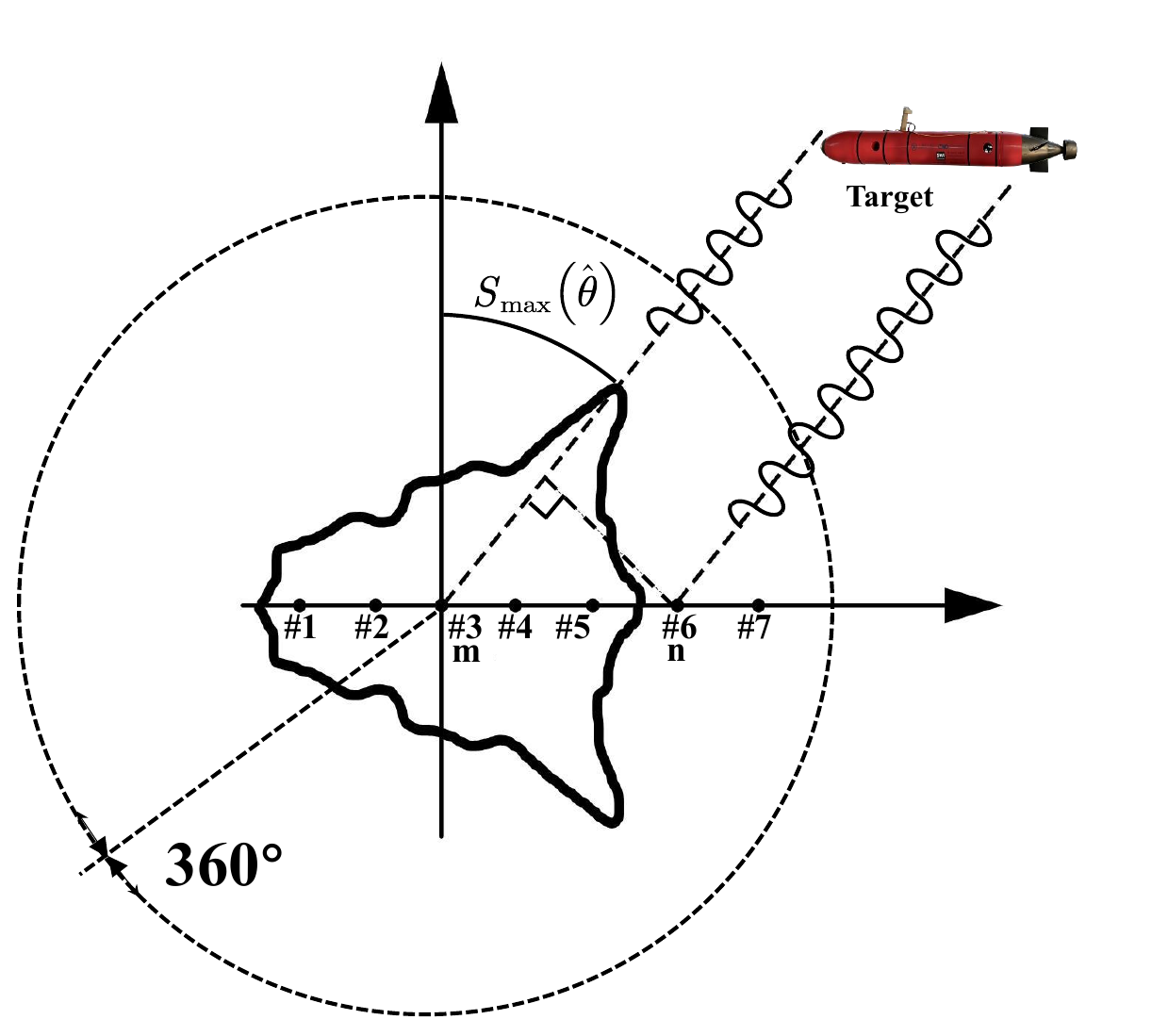}
	\caption{Geometric illustration of the SRP-based acoustic source localization principle for a specific hydrophone pair \(m\) and \(n\) under the far-field assumption. The dashed circle denotes the set of all possible source directions. The solid contour represents the response curve evaluated over the defined azimuth coverage. The estimated source direction corresponds to the maximum of the spatial response. Notably, the response curve is symmetric with respect to the line array axis, which indicates the inherent left-right ambiguity of the line array configuration. Since the SRP algorithm accumulates the contributions from all hydrophone pairs within the array, the final output power is obtained by summing these individual responses.}
	\label{srpphat}
\end{figure}

The geometric principle of this localization process is illustrated in Fig. ~\ref{srpphat}. To assess the validity of the far-field assumption, the relevant physical dimensions are considered. The UUV length is \(L_{\mathrm{UUV}}=6.38\) m. As a practical engineering criterion, the far-field distance is taken as ten times the UUV length, i.e., \(r_{\mathrm{far}}=10L_{\mathrm{UUV}}=63.8\) m. Since the observation range is approximately \(r=80\) m \((\approx12.5L_{\mathrm{UUV}})\), which exceeds \(r_{\mathrm{far}}\), the far-field assumption is considered acceptable for this engineering analysis.
Consequently, under the far-field assumption, the dashed-line circle represents the steering directions traversed in the spatial domain, whereas the black solid contour denotes the corresponding output power after the spatial scan. The global maximum of this power response is assumed to be the target bearing angle.

Mathematically, the SRP output for a candidate steering direction \(\hat{\mathbf{r}}\) is formulated as:

\begin{equation}
S(\hat{\mathbf{r}}) = \sum_{m=1}^{K} \sum_{n=m+1}^{K} R_{mn}^{\text{PHAT}} \left( \frac{d_{m,n} \hat{\mathbf{r}} \cdot \hat{\mathbf{q}}_{m,n}}{c} \right),
\label{eq:srp}
\end{equation}
where \(K\) denotes the total number of hydrophone elements (here $K=7$), and \(R_{mn}^{\text{PHAT}}\) represents the GCC-PHAT cross-correlation function between the sensor pair \(m\) and \(n\). The term \({d_{m,n} \hat{\mathbf{r}} \cdot \hat{\mathbf{q}}_{m,n}}/{c}\) represents the theoretical time delay corresponding to the expected direction \(\hat{\mathbf{r}} = (\theta, \phi)\), where \(d_{m,n}\) is the physical distance between elements, \(\hat{\mathbf{q}}_{m,n}\) is the unit vector connecting them, and \(c\) is the sound speed in water. 

The estimated azimuth angle is determined by traversing the entire spatial domain and identifying the direction corresponding to the maximum output power. This search process is mathematically formulated as:
\begin{equation}
(\hat{\theta}, \hat{\phi_0}) = \arg \max_{(\theta, \phi) \in \Omega} S(\theta, \phi_0).
\label{eq:srp_max}
\end{equation}
where $\Omega$ is the space all over the 4$\pi$.  Because the localization problem is restricted to a two-dimensional plane, the elevation angle \(\phi\) is fixed at \(\phi_0\) as a constant according to the adopted coordinate convention, and only the azimuth angle \(\theta\) is estimated. The sideband spacing is inherently related to the shaft rotation frequency $f_s$ through the following expression \cite{railey2020acoustic}:
\begin{equation}
f_m = p \cdot f_s,
\label{eq:sideband_rpm}
\end{equation}
where \(f_m\) denotes the sideband spacing and \(p\) represents the number of permanent magnetic poles in the motor. Consequently, given that the pole number \(p\) is known a priori, the shaft rotation frequency \(f_s\) can be indirectly determined by measuring the sideband spacing \(f_m\).

However, the shaft rotational speed does not directly correspond to the vehicle forward speed because the propulsion characteristics and hydrodynamic resistance introduce a nonlinear relationship between these quantities \cite{fossen2021handbook,carlton2018marine}. Therefore, following the RPM-to-speed conversion strategy adopted in previous acoustic UUV studies \cite{10.1121/10.0009568}, an empirical RPM-speed model is established in this work by using the measured shaft rotational speed and the corresponding vehicle speed. A polynomial function is employed to represent this calibrated relationship:
\begin{equation}
v = \sum_{k=0}^{\infty} a_k n^k,
\label{eq:poly_fit}
\end{equation}
where \(v\) denotes the vehicle speed in meters per second (\text{m/s}), \(n\) denotes the shaft rotational speed in revolutions per minute (RPM), and \(a_k\) are the polynomial coefficients obtained from the regression analysis. To establish this mapping, a dataset comprising the shaft rotational speed (RPM) and the corresponding vehicle speed was collected and transmitted in real time during the 200 s mission, serving as the basis for the regression analysis.

\begin{figure}
	\centering
		\includegraphics[width=0.4\textwidth]{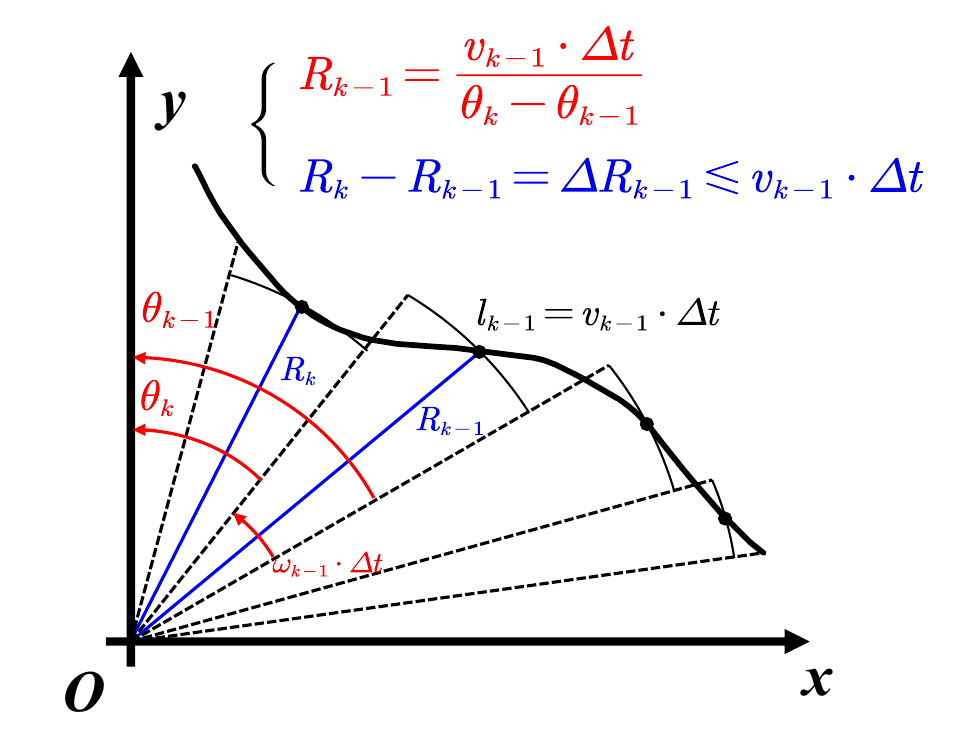}
	\caption{Geometric illustration of the single-step kinematics within the CV-CT model, where the origin (O) of the Cartesian coordinate system is located at the center of the hydrophone array, and the $x$-axis is aligned with the array broadside direction. The solid black curve represents the actual trajectory of the UUV, whereas the black circular arcs represent the modeled trajectory based on the constant-turn-rate assumption. Parameters \(\theta_{k-1}\) and \(\theta_k\) denote the bearing angles at consecutive time steps, \(l_{k-1}\) denotes the arc length traversed during the single step, and \(R_{k-1}\) and \(R_k\) are the corresponding curvature radii. Note that \(\Delta t\) in this schematic is deliberately enlarged for clarity.
    In practical implementation, it is significantly smaller (typically at the second level), making the modeled arc closely fit the actual trajectory. The radius change is constrained by \(\Delta R_{k-1} \leq v_{k-1} \cdot \Delta t\).}
	\label{cvct}
\end{figure}

\subsection{State Estimation and Tracking Model}
\label{State Estimation and Tracking Model} 

To address the challenges of tracking a maneuvering UUV under realistic acoustic conditions, the CV-CT model is adopted \cite{li2003survey}. It is important to note that, within this framework, the measurement vector consists of only two acoustic observables: the vehicle speed \(v\) and the bearing angle \(\theta\).

The exclusion of the range rate as a measurement is justified by the physical constraints of our acoustic measurements. Accurate Doppler shift estimation requires precise a priori knowledge of the true motor switching frequency \cite{10.1121/10.0009568}. However, in our scenario, the prior knowledge of the switching frequency is imprecise (only an approximate range is available) or entirely unknown. Consequently, the high-frequency motor tones measured by the line array represent only the Doppler-shifted switching frequency. However, since the original switching frequency remains unknown, the magnitude of the Doppler shift cannot be determined, and thus the range rate cannot be reliably estimated. Therefore, the observability of the vehicle is based solely on the measurable speed and bearing.

Based on the two measured observables (vehicle speed \(v\) and bearing angle \(\theta\)), the CV-CT model is employed. The geometric relationship of the single-step kinematics is illustrated in Fig.~\ref{cvct}. Within a single time step, the arc length \(l_{k-1}\) traversed by the vehicle equals the product of its speed \(v_{k-1}\) and the sampling time interval \(\Delta t\):
\begin{equation}
l_{k-1} = v_{k-1} \cdot \Delta t.
\end{equation}

Correspondingly, the curvature radius \(R_{k-1}\) of the single-step arc is defined as the ratio of the arc length to the change in bearing angle:
\begin{equation}
R_{k-1} = \frac{v_{k-1} \cdot \Delta t}{\theta_k - \theta_{k-1}}.
\end{equation}

To ensure the geometric consistency of the state transition, the change in the arc radius between consecutive time steps must be physically feasible. Since the maximum linear distance the vehicle can travel within a single step is \(v_{k-1} \cdot \Delta t\), the magnitude of the radius variation is strictly bounded by:
\begin{equation}
R_k - R_{k-1} = \Delta R_{k-1} \leq v_{k-1} \cdot \Delta t.
\end{equation}

Two aspects should be clarified regarding this geometric model. First, when the time interval \(\Delta t\) is sufficiently small, the modeled arc exhibits negligible deviation from the actual trajectory, ensuring high tracking accuracy. Second, the aforementioned radius constraint guarantees that the vehicle cannot instantaneously change its turning radius beyond its physical displacement within the time step. This holds even in the extreme case where the UUV moves directly toward the observation point (or the array), as the maximum change in the radius is still bounded by \(v_{k-1} \cdot \Delta t\).

\begin{figure}
	\centering
		\includegraphics[width=0.5\textwidth]{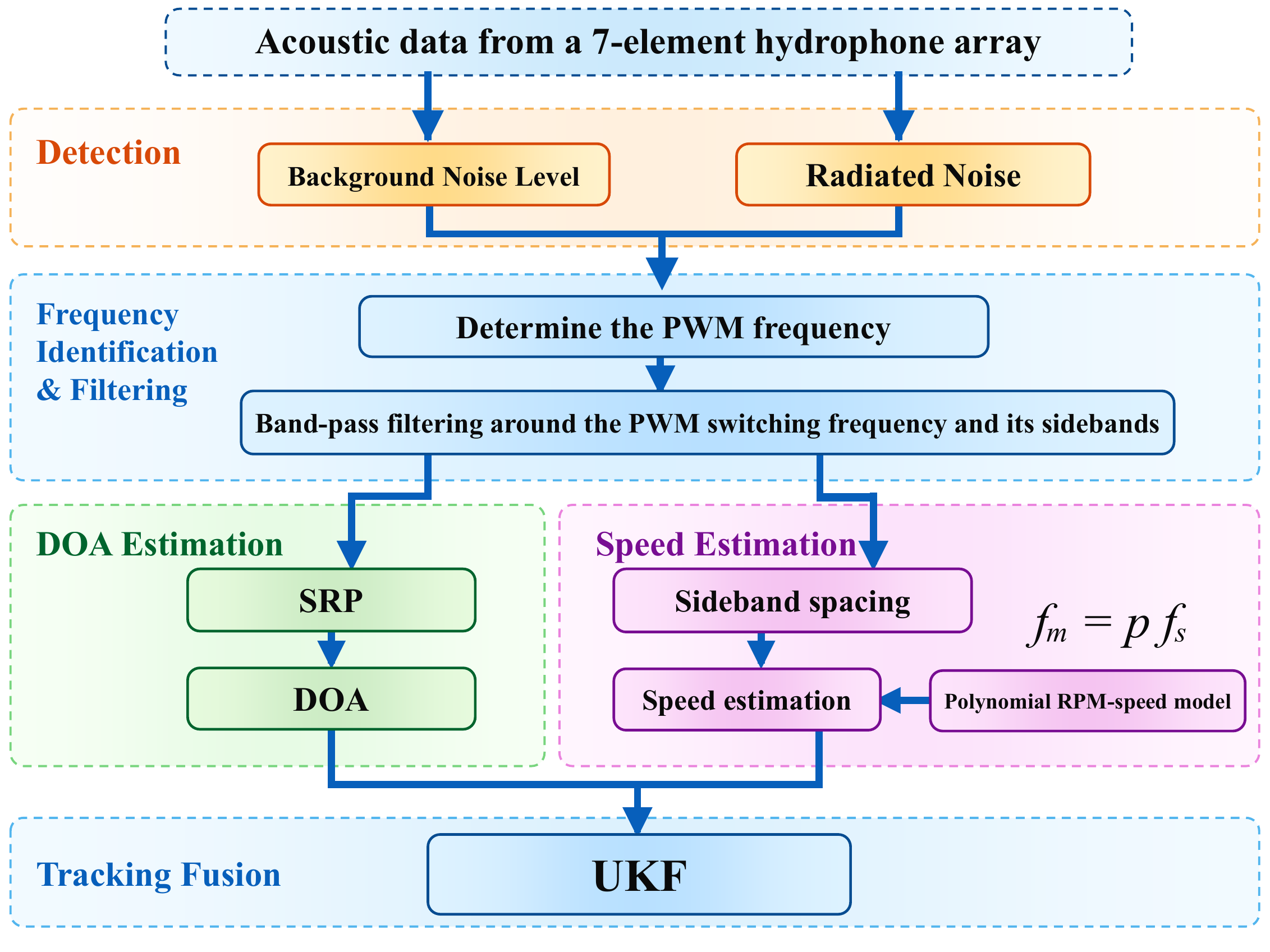}
	\caption{The signal processing chain for the detection, localization, and tracking of the UUV based on the motor acoustic signatures. }
	\label{flow}
\end{figure}

Based on the kinematic model described above, the state vector of the UUV is defined as \(\mathbf{x}_k = [\theta_k, \omega_k, v_k]^T\), where \(\theta_k\) denotes the bearing angle, \(\omega_k\) represents the turn rate, and \(v_k\) is the vehicle speed. In this work, the UKF is adopted to process the acoustic measurements and estimate the UUV state \cite{wan2000unscented}.

The discrete-time state equation, which governs the propagation of the state from step \(k-1\) to \(k\), is given by:
\begin{equation}
\begin{bmatrix}
\theta_k \\
\omega_k \\
v_k
\end{bmatrix}
=
\begin{bmatrix}
1 & \Delta t & 0 \\
0 & 1 & 0 \\
0 & 0 & 1
\end{bmatrix}
\begin{bmatrix}
\theta_{k-1} \\
\omega_{k-1} \\
v_{k-1}
\end{bmatrix}
+ \mathbf{w}_{k-1},
\end{equation}
where \(\Delta t\) is the sampling interval and \(\mathbf{w}_{k-1}\) denotes the process noise vector.

To fuse the acoustic measurements into the estimation framework, the observation equation is formulated as:
\begin{equation}
\begin{bmatrix}
\theta_k^{\text{meas}} \\
v_k^{\text{meas}}
\end{bmatrix}
=
\begin{bmatrix}
1 & 0 & 0 \\
0 & 0 & 1
\end{bmatrix}
\begin{bmatrix}
\theta_k \\
\omega_k \\
v_k
\end{bmatrix}
+ \mathbf{v}_k,
\end{equation}
where \(\theta_k^{\text{meas}}\) and \(v_k^{\text{meas}}\) are the measured bearing angle and speed, respectively, and \(\mathbf{v}_k\) is the measurement noise vector. Both the process noise \(\mathbf{w}_{k-1}\) and the measurement noise \(\mathbf{v}_k\) are assumed to follow Gaussian distributions, as commonly adopted in the UKF framework. 
Through the prediction and update steps of the UKF, the state variables are propagated and refined recursively to achieve an accurate and robust estimate of the UUV trajectory.

\subsection{Signal Processing Framework}
\label{Signal Processing Framework} 
An overview of the proposed signal processing framework for passive detection, localization, and tracking of the UUV is illustrated in Fig.~\ref{flow}. The key steps are as follows: (i) the acoustic data acquired by the 7-element hydrophone array are analyzed to characterize the background noise level and identify the radiated noise, enabling the detection of the UUV; (ii) the PWM switching frequency is identified from the detected spectral lines; (iii) band-pass filtering is applied around the PWM switching frequency and its associated sidebands; (iv) the filtered signals are processed through two parallel branches: in the DOA estimation branch, SRP is applied to estimate the source bearing, while in the speed estimation branch, the sideband spacing is used to determine the shaft rotation frequency according to \(f_m=p f_s\), which is subsequently converted into vehicle speed using the calibrated polynomial RPM-speed model; and (v) the estimated DOA and vehicle speed are fused using the UKF for trajectory reconstruction.

\section{Experimental results and analysis}
\label{sec:radforce}

\subsection{Acoustic Feature Analysis}
\label{Acoustic Feature Analysis} 
\begin{figure}
	\centering
		\includegraphics[width=0.4\textwidth]{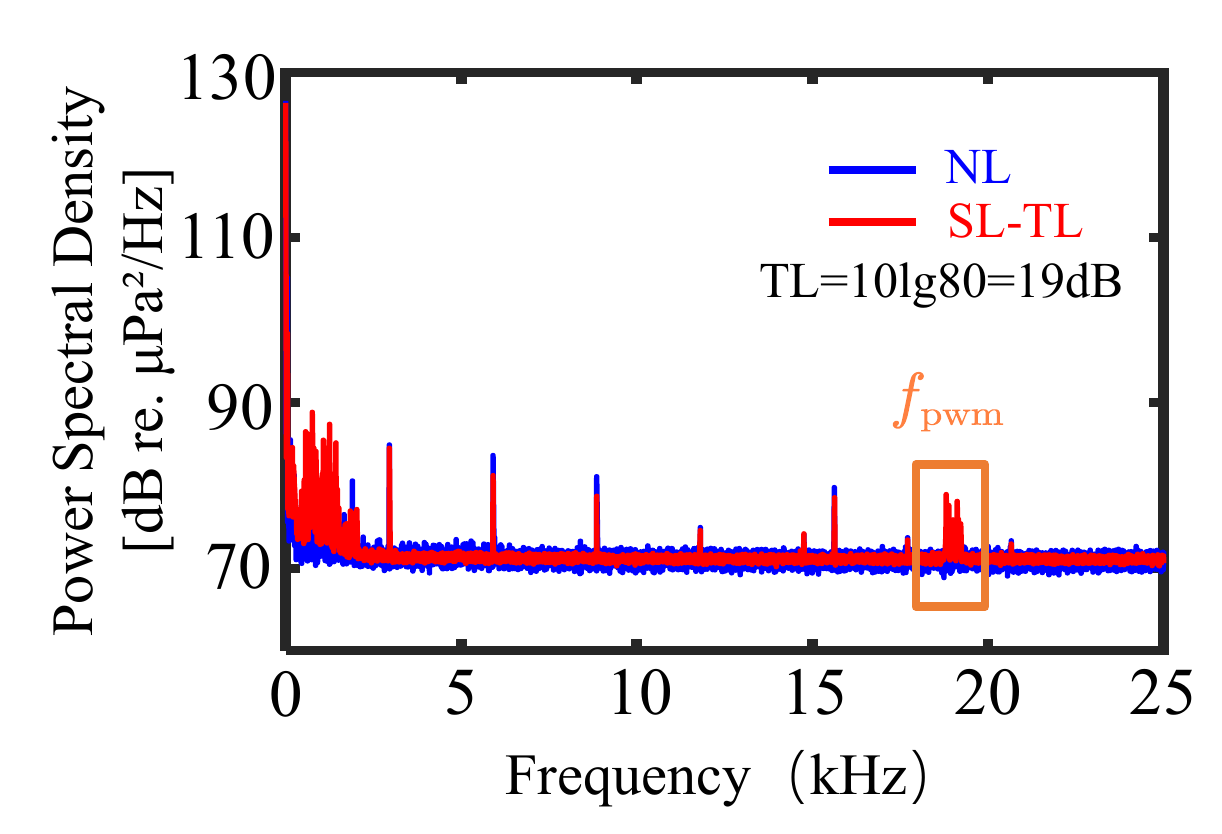}
	\caption{Power spectral density (PSD) of the radiated noise from the UUV. The blue curve represents the measured background noise level (NL), while the red curve represents the source level (SL) modified with the the transmission loss (TL). The source-to-receiver range of approximately 80 m was obtained from the post-processed GPS/INS navigation solution of the UUV. By assuming the scylindrical spreading, the geometrical spreading loss was estimated as \(TL=10\log_{10}(r)\), yielding approximately 19 dB at \(r=80\) m. The orange box highlights the prominent tone at the PWM switching frequency (\(f_{\text{PWM}}\)) of the BLDC motor.}
	\label{sl}
\end{figure}

To characterize the acoustic signature of the UUV prior to tracking, the acquired data were first analyzed in the frequency domain. The power spectral density (PSD) of the radiated noise was estimated using Welch's method \cite{welch1967use}, which is formulated as
\begin{equation}
P_{xx}(f) = \frac{1}{f_s \cdot U} \left| \text{FFT}\big(w(n) \cdot x(n)\big) \right|^2,
\label{eq:welch_psd}
\end{equation}
where \(U = \sum_{n=0}^{N-1} w^2(n)/N\) represents the normalization factor of the Hamming window function \(w(n)\). The resulting PSD is presented in Fig.~\ref{sl}. The blue curve represents the measured background noise level at the receiver, while the red curve denotes the source level after compensating for a transmission loss of approximately 19 dB at an approximate range of 80 m from the deployment boat of the line array. 
The range was determined from the post-processed GPS/INS navigation solution of the UUV, and the transmission loss was estimated assuming cylindrical spreading, i.e., \(TL=10\log_{10}(r)\), yielding approximately 19 dB at \(r=80\) m. A prominent tonal component is observed at approximately 19 kHz, corresponding to the PWM switching frequency of the BLDC motor. Meanwhile, discrete spectral lines corresponding to the propeller shaft frequency, blade passing frequency, and their harmonics are also prominent in the lower frequency bands. 
Specifically, the low-frequency spectral components arise from the periodic mechanical rotation of the propeller, whereas the high-frequency tonal components consist of the PWM switching-frequency carrier and its associated sidebands. It should be emphasized that both the low-frequency propeller-related spectral lines and the high-frequency motor tonal components are closely correlated with the shaft rotational speed, thereby providing essential acoustic cues for the subsequent speed estimation and passive tracking.

\begin{figure}
	\centering
		\includegraphics[width=0.4\textwidth]{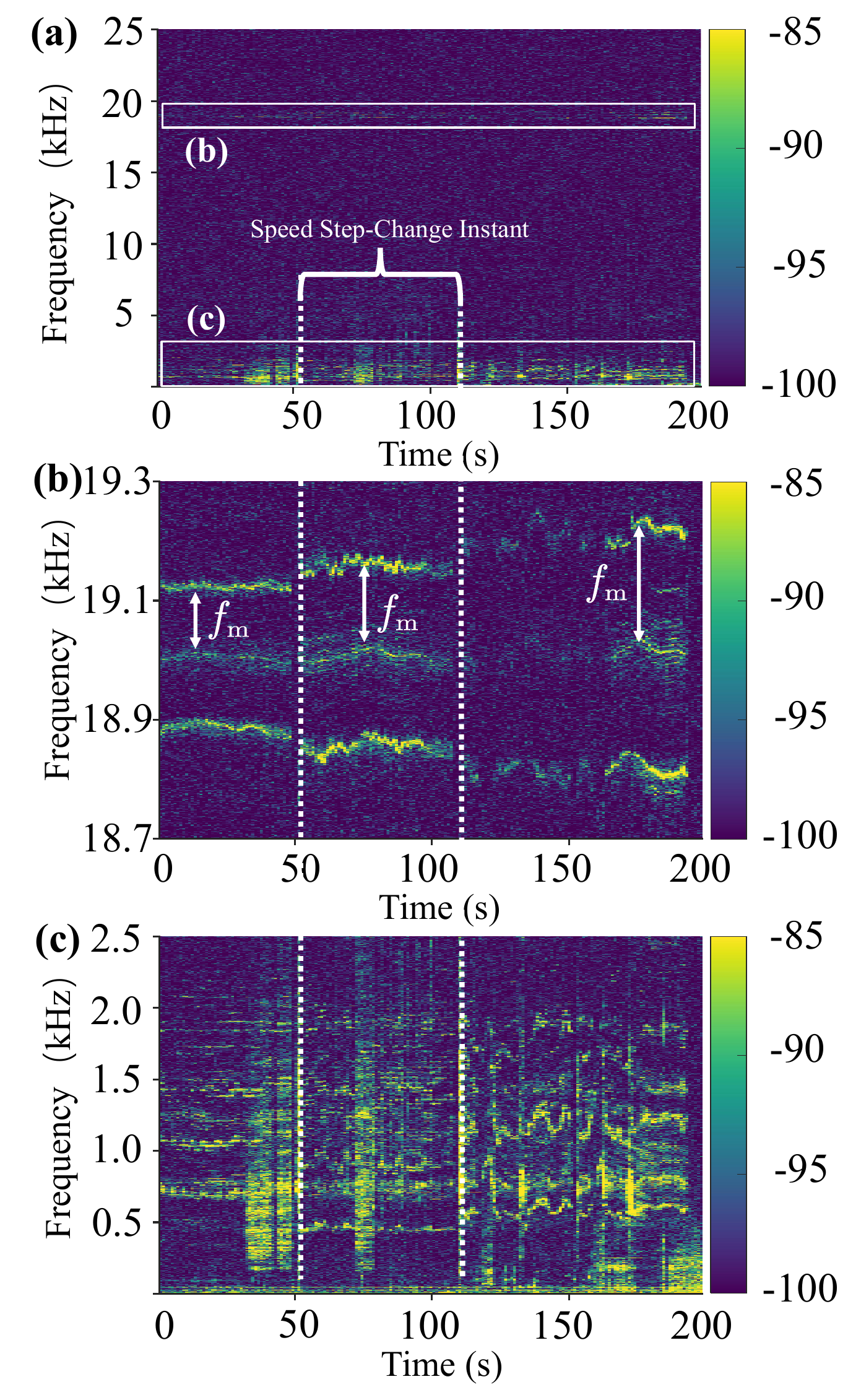}
	\caption{LOFAR spectra of the acoustic data collected during the lake experiment. (a) Wideband LOFAR spectrum from 0 to 25 kHz, with the white dashed lines marking the speed step-change instants. (b) Enlarged view of the high-frequency band from (a), showing the motor PWM switching frequency and its associated sidebands. (c) Enlarged view of the low-frequency band from (a), showing the propeller-related spectral lines and their harmonics.}
	\label{lofar}
\end{figure}

Although the power spectral density analysis reveals the average spectral characteristics over the entire maneuver, a time-frequency representation is indispensable for investigating the transient acoustic behaviors induced by speed variations. Consequently, the Low-Frequency Analysis and Recording (LOFAR) spectra of the collected acoustic data are presented in Fig.~\ref{lofar}. To obtain this time-frequency representation, the short-time Fourier transform (STFT) is applied to the time series \cite{allen1977short}, which is defined as:
\begin{equation}
\text{STFT}\{x(t)\}(\tau, \omega) = \int_{-\infty}^{\infty} x(t) \cdot w(t-\tau) \cdot e^{-j\omega t} dt,
\label{eq:stft}
\end{equation}
where \(x(t)\) is the input signal, \(w(t)\) denotes the Hamming window function, and \(\tau\) and \(\omega\) represent the time shift and angular frequency, respectively.

The wideband LOFAR spectrum in Fig.~\ref{lofar}(a) provides a global overview of the acoustic energy distribution from 0 to 25 kHz over the entire 200 s maneuver. Two primary frequency bands are of specific interest: the low-frequency band [shown in Fig.~\ref{lofar}(c)], which is dominated by propeller-induced noise, and the high-frequency band [shown in Fig.~\ref{lofar}(b)], which consists of the PWM switching frequency and its associated sidebands. 

Throughout the maneuver, the speed profile can be clearly divided into three distinct stages: 3 knots, 4 knots, and 5 knots. The speed step-change instants between these speed stages are indicated by the white dashed vertical lines in the spectrograms. Specifically, the first white dashed line (at approximately 51 s) marks the transition from 3 knots to 4 knots, while the second line (at approximately 113 s) marks the transition from 4 knots to 5 knots. During these speed step-change instants, a pronounced generation of broadband noise is observed across the spectrum, which is particularly prominent and clearly discernible in the low-frequency band. 

Furthermore, the PWM switching frequency is observed at approximately 19 kHz, which aligns well with the a priori switching frequency. Sidebands with a spacing of \(f_m\) appear on both sides of the switching frequency. Notably, as the speed increases, the sideband spacing \(f_m\) also increases accordingly, which is consistent with the relation \(f_m = p \cdot f_s\). Since the sideband spacing fundamentally arises from the modulation of the shaft frequency onto the PWM switching frequency, the low-frequency spectral lines also exhibit a direct correspondence with the shaft rotational speed, thereby providing complementary information for vehicle-speed estimation.

\subsection{DOA Estimation}
\label{DOA Estimation} 

Prior to the field experiment, the effectiveness of the proposed SRP-based DOA estimation method was validated through numerical simulations. To mimic the acoustic signature of the UUV motor, a synthetic pulse signal was generated with a PWM switching-frequency carrier of 19 kHz, which represents the primary component of the switching frequency band. To accurately reproduce the sideband characteristics, a sideband spacing of 50 Hz was introduced, resulting in sidebands at \(f_1 = 19.05\) kHz and \(f_2 = 18.95\) kHz. The true bearing angle of the source was set to \(30^\circ\), and the inter-element spacing of the simulated array was 2 cm.

\begin{figure*}
	\centering
		\includegraphics[width=0.7\textwidth]{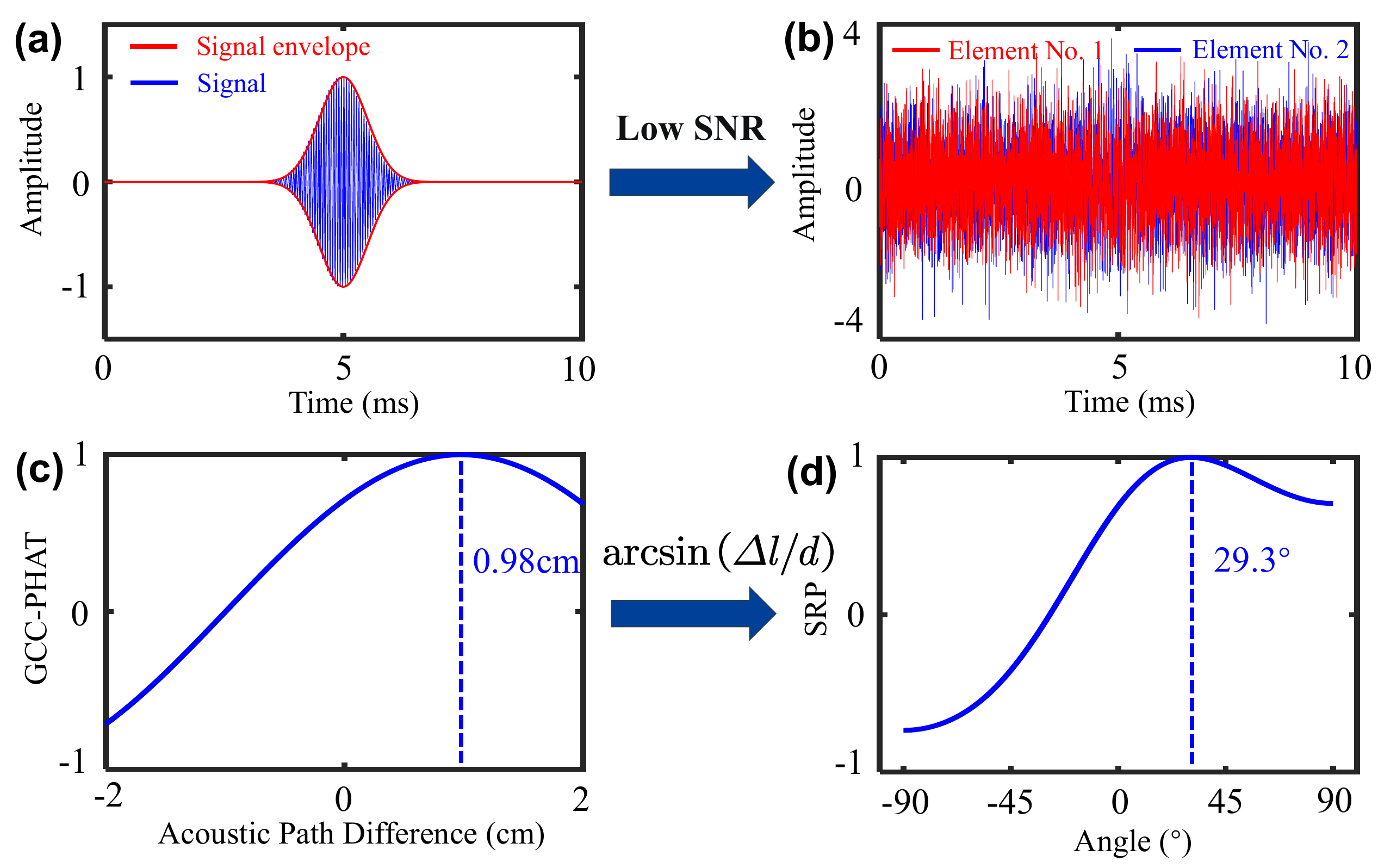}
	\caption{DOA simulation results for a single hydrophone pair based on the SRP method. (a) The original synthetic pulse signal (carrier frequency \(f_0 = 19\) kHz) with sidebands spaced at 50 Hz and its envelope. (b) The received signals of two adjacent hydrophone elements under low SNR conditions. (c) The GCC-PHAT cross-correlation function, from which the acoustic path difference of 0.98 cm is determined. (d) The estimated DOA of 29.3\(^\circ\) obtained via $\hat{\theta}=\sin^{-1}\left({\Delta l}/{d}\right)$, which aligns with the true bearing angle of 30\(^\circ\).}
	\label{srp}
\end{figure*}

The signal was subsequently tested under a low signal-to-noise ratio (SNR) condition to evaluate the robustness of the algorithm. The simulation results are presented in Fig.~\ref{srp}. The original clean pulse signal and its envelope are depicted in Fig.~\ref{srp}(a), while Fig.~\ref{srp}(b) illustrates the received signals by two adjacent hydrophone elements (Element No. 1 and Element No. 2) under severe noise contamination. By applying the GCC-PHAT weighting, the cross-correlation function was calculated, and the acoustic path difference was determined to be 0.98 cm, as shown in Fig.~\ref{srp}(c). Finally, based on the geometric relationship between the array spacing and the sound propagation path, the DOA was estimated from the geometric relation $\hat{\theta}=\sin^{-1}\left({\Delta l}/{d}\right)$. As shown in Fig.~\ref{srp}(d), the estimated DOA is 29.3\(^\circ\), which agrees well with the true bearing angle of 30\(^\circ\). The simulation results confirm the high accuracy and robustness of the proposed SRP-based DOA estimation method under low SNR conditions.

Motivated by the validated simulation results, the SRP-based DOA estimation method was subsequently applied to the real lake experiment data. The processing procedure is described as follows. The presence of the UUV is first determined by an energy-based detection criterion. In this step, the acoustic energy in the mid-to-high frequency band is compared against the ambient noise level, where a significant energy surplus confirms the presence of the target. Following this detection, the processing focuses on the switching frequency band. After identifying the switching frequency, its associated sidebands are extracted. Notably, while multiple sidebands corresponding to \(1 \times f_m\), \(2 \times f_m\), etc., are clearly observable under the high SNR conditions of the controlled lake experiments, only the most prominent first-order sideband pair (\(1 \times f_m\)) can be resolved in the complex and noisy lake environment. Consequently, narrowband band-pass filters are applied to isolate the switching frequency and this dominant sideband pair, yielding three distinct frequency components that serve as the inputs for the subsequent DOA estimation.

\begin{figure}
	\centering
		\includegraphics[width=0.35\textwidth]{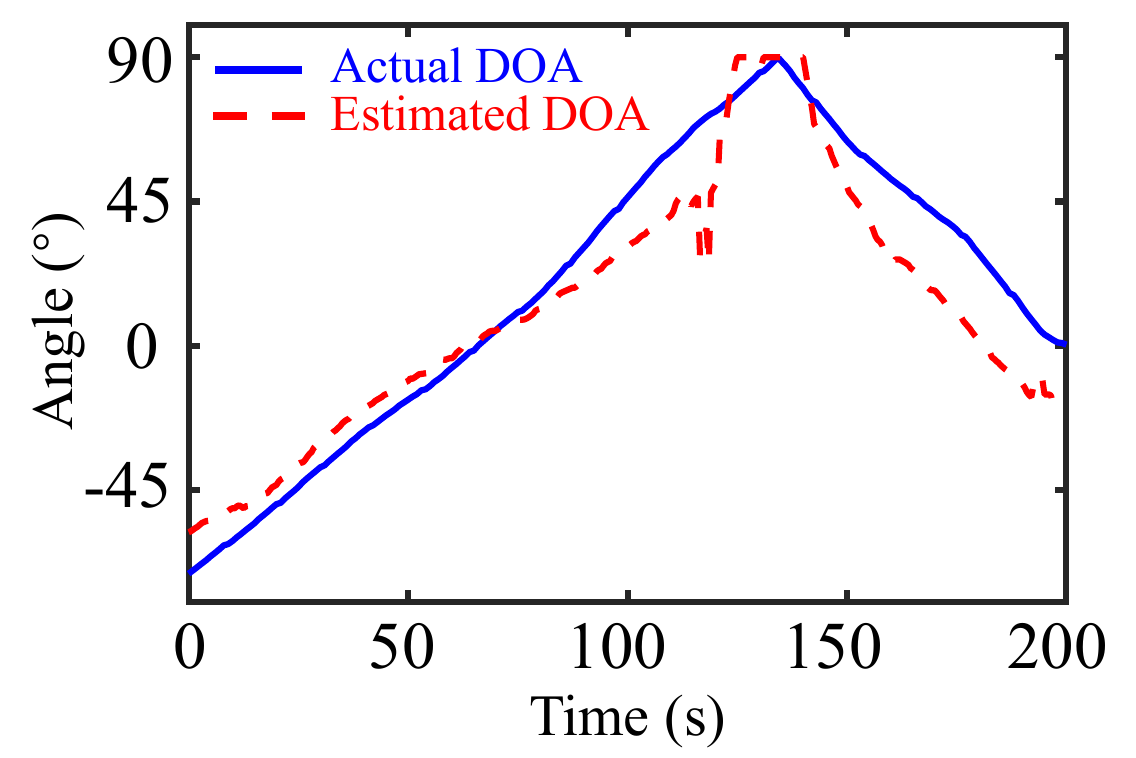}
	\caption{Time-series validation of the DOA estimation results in the lake experiment. Comparison between the estimated DOA (red dashed line) and the actual DOA (blue solid line). The estimation shows better agreement near the array broadside direction ($\theta=0^\circ$), while larger deviations occur near the end-fire direction ($|\theta|\approx90^\circ$). The absolute value is used to account for the two end-fire directions on opposite sides of the linear array, corresponding to $\theta=+90^\circ$ and $\theta=-90^\circ$.}
	\label{doa}
\end{figure}

By fully exploiting the seven-element hydrophone array, the SRP method is employed to estimate the DOA, and the corresponding results are presented in Fig.~\ref{doa}. 
Overall, the estimation error is minimized when the target is near the broadside direction of the array, and it increases significantly as the target approaches the end-fire direction. This observed trend aligns well with the inherent angular resolution limitations of a uniform linear array (ULA). 

\begin{figure*}
	\centering
		\includegraphics[width=0.7\textwidth]{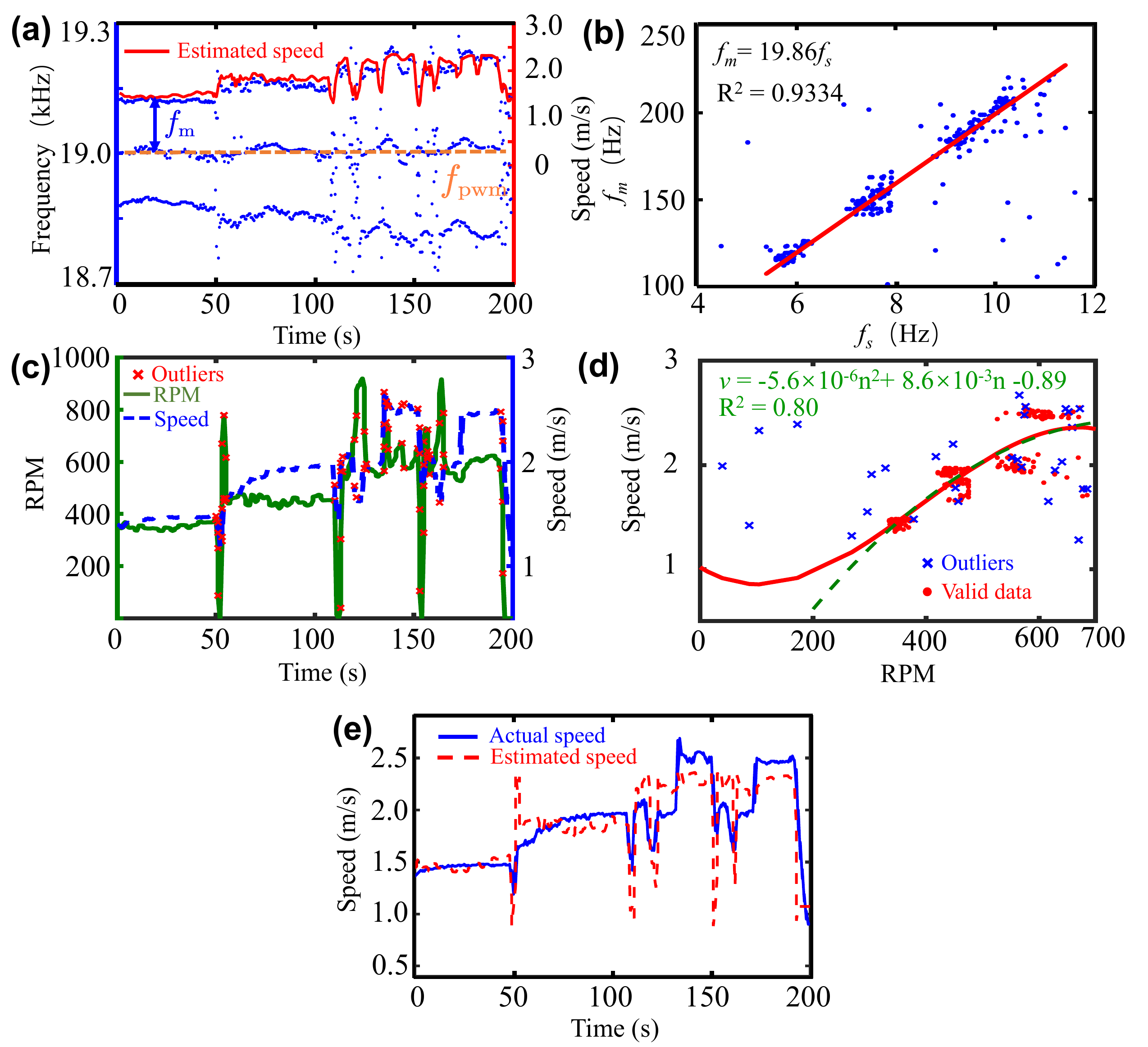}
\caption{Speed estimation results based on PWM switching-frequency sidebands.
(a) Detection of the PWM switching-frequency carrier and its sidebands, with the red curve indicating the estimated vehicle speed.
(b) Validation of the sideband-spacing relation $f_m=p f_s$, where the blue dots represent measured data and the red line denotes the zero-intercept linear fit, yielding a slope of 19.86 and $R^2=0.9334$, consistent with the motor pole number ($p=20$).
(c) Time series of the shaft rotational speed (green) and vehicle speed (blue), obtained from the UUV's onboard motor speed sensor and inertial navigation system (INS), respectively. These measurements constitute the calibration dataset for the RPM--speed model, with red crosses indicating excluded outliers.
(d) Polynomial regression of the calibration dataset to determine the RPM--speed model coefficients, expressed as $v=\sum_{k=0}^{K}a_k n^k$, where $n=60f_s$. The red solid line represents the original cubic polynomial fit, while the green dashed line denotes the quadratic fit over 200--700 RPM ($R^2=0.80$).
(e) Comparison between the estimated and actual vehicle speeds over the 200 s observation period.}
	\label{result}
\end{figure*}

Specifically, for a ULA, the phase difference between adjacent elements, as a function of the bearing angle \(\theta\), is given by:
\begin{equation}
\Delta\phi = \frac{2\pi d \sin\theta}{\lambda},
\label{eq:phase_diff}
\end{equation}

The sensitivity of the array to angular perturbations is fundamentally characterized by the derivative of the inter-element phase difference with respect to the bearing angle \(\theta\):

\begin{equation} 
\frac{d(\Delta\phi)}{d\theta} = \frac{2\pi d \cos\theta}{\lambda}.
\label{eq:phase_sensitivity}
\end{equation}

As indicated by Eq.~\eqref{eq:phase_sensitivity}, the rate of phase variation is directly proportional to \(\cos\theta\). Consequently, for a target located at broadside (i.e., \(\theta = 0^\circ\)), a small perturbation in the bearing angle induces a maximal variation in the inter-element phase difference, thereby yielding the highest angular resolution. In contrast, as the target approaches the end-fire direction (i.e., \(\theta \rightarrow 90^\circ\)), the phase difference becomes asymptotically insensitive to angular variations since \(\cos\theta \rightarrow 0\), which results in a significant degradation of the estimation accuracy. This observed trend is consistent with the geometric characteristics of the ULA. Specifically, the effective array aperture, which represents the projected length of the array onto the plane perpendicular to the incident wavefront, approaches its minimum in the end-fire direction, thereby fundamentally limiting the bearing estimation capability \cite{van2002optimum}. To overcome this inherent limitation, alternative array configurations, such as cross-shaped arrays or circular arrays \cite{tayem2008reply,mathews1994eigenstructure}, are commonly adopted in practical applications to resolve the angular ambiguity and enhance the estimation performance in the end-fire region which will be explored in future and not be discussed in this work.

\subsection{Speed Estimation}
\label{Speed Estimation} 

As shown in Fig.~\ref{result}(a), the PWM switching-frequency carrier and its associated sidebands are identified from the received acoustic signals. Following the extraction of the three distinct frequency components (the switching frequency and its sidebands) via narrowband bandpass filtering, the shaft rotation frequency can be estimated from the sideband spacing using Eq.~\eqref{eq:sideband_rpm}, which is further verified with the experimental data in Fig.~\ref{result}(b). However, the estimated shaft rotational speed cannot be directly converted to the vehicle forward speed without a calibrated vehicle-specific RPM-speed relationship. Therefore, the empirical RPM-speed model established in Subsec.~\ref{Acoustic Array Data Analysis}  is used to convert the estimated RPM into vehicle forward speed. 

Furthermore, during the step-change speed maneuvers, the estimated RPM may exhibit transient spikes. To prevent these transient spikes from distorting the calibration of the RPM-speed model, a constraint is imposed on the temporal rate of change of the estimated RPM, \(d(\mathrm{RPM})/dt\). Since these transient instabilities are brief and have a limited impact on the overall trajectory, imposing such a constraint is justified and can effectively suppress the estimation bias induced by these local outliers. The calibration dataset, comprising the shaft rotational speed measured by the onboard motor speed sensor and the corresponding vehicle speed obtained from the inertial navigation system (INS), is shown in Fig.~\ref{result}(c). The resulting polynomial fitting results are presented in Fig.~\ref{result}(d). 

It can be observed that the outliers predominantly occur at the instants of speed step-changes and deviate noticeably from the fitted curve, while the valid data points are primarily concentrated within the 200–700 RPM range. The red solid line represents the original cubic polynomial fit, whereas the green dashed line represents a quadratic polynomial fit restricted to the 200–700 RPM range. The latter provides a simpler representation of the nonlinear relationship between shaft rotational speed and vehicle forward speed within the primary operating range.

\subsection{Trajectory Estimation}
\label{Trajectory Estimation} 

\begin{figure}
	\centering
		\includegraphics[width=0.4\textwidth]{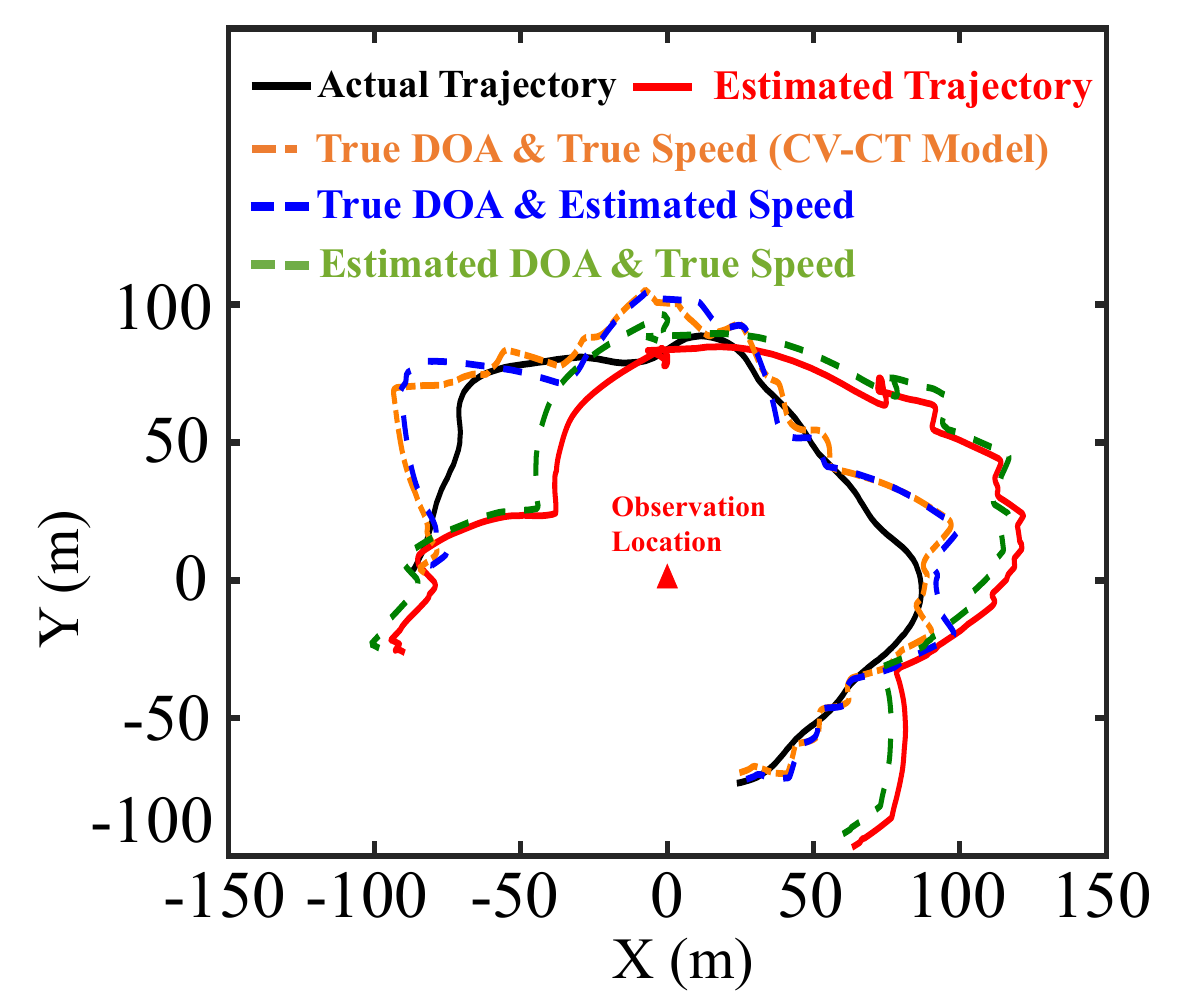}
	\caption{Comparison of the estimated UUV trajectory against the actual trajectory in a two-dimensional Cartesian coordinate system, with the origin located at the center of the hydrophone array and the positive $x$-axis aligned with the array broadside direction. The black solid line represents the ground-truth trajectory obtained from the post-processed GPS/INS navigation solution of the UUV. The red solid line denotes the reconstructed trajectory using the UKF with both estimated DOA and estimated speed. The orange dashed line represents the trajectory reconstructed using the CV-CT model with true DOA and true speed. The blue dashed line represents the trajectory obtained using true DOA and estimated speed, while the green dashed line represents the trajectory obtained using estimated DOA and true speed. The red triangle marks the observation location of the hydrophone array.}
	\label{trajectory}
\end{figure}

Recall that the entire processing flowchart is detailed in Subsec.~\ref{Signal Processing Framework}, and the corresponding DOA and speed estimation results can be obtained as shown in Figs.~\ref{doa} and \ref{result}(e), respectively. 
The ground-truth DOA and speed are both derived from the real-time feedback data of the UUV. Specifically, the real-time latitude and longitude information is provided by the onboard inertial navigation system (INS), and the ground-truth speed is also derived from the INS. Additionally, the actual shaft rotation frequency is obtained from the internal speed sensor of the motor. These data collectively serve as the true position and speed reference for validating the proposed method. It should be noted that the present study does not account for the measurement errors inherent in these onboard sensors, which may be one of the potential error sources in this experimental evaluation.

After integrating the two estimated state variables from the array signal processing into the CV-CT model, the reconstructed trajectory is presented in Fig.~\ref{trajectory}. To systematically investigate the underlying sources of the observed deviations, a detailed error attribution analysis was conducted. Three primary factors are suspected to contribute to the degradation of the trajectory estimation accuracy: (i) the inherent limitations of the CV-CT model, which only considers the magnitude of the velocity without accounting for the direction of motion; (ii) the potential large errors in the speed estimation, which may be affected by transient RPM outliers or inaccuracies in the calibrated RPM-speed model; and (iii) the potential inaccuracies in the DOA estimation, particularly due to the insufficient angular resolution near the end-on direction. In the following analysis, the specific impacts of these three factors on the final tracking result are examined in detail.

(i) To validate the effectiveness of the CV-CT model, the bearing angle derived from the latitude and longitude solution provided by the INS was treated as the true bearing, and the speed provided by the INS was treated as the true speed. These ground-truth values were directly input into the CV-CT model, generating the trajectory depicted by the orange curve. The orange curve was then compared with the actual ground-truth trajectory (black curve). The two curves exhibit a high degree of overlap, thereby validating the effectiveness of the CV-CT model when accurate inputs are provided.

(ii) To isolate the impact of the speed estimation error, the true DOA combined with the estimated speed was input into the model as given by the blue curve. When compared to the orange curve (true DOA \& true speed), the blue curve exhibits a high degree of overlap. Since only the input speeds are different, the reliability of the sideband-based speed estimation can be verified.

(iii) To isolate the impact of the DOA estimation error, the estimated DOA combined with the true speed was input into the model as indicated by the green curve. In contrast to case (ii), the green curve exhibits a significant deviation from the orange curve (true DOA \& true speed). Since the only variable between these two cases is the DOA source, the influence of the DOA estimation error is thereby identified as the primary factor contributing to the overall trajectory error.

\begin{figure*}
	\centering
		\includegraphics[width=1\textwidth]{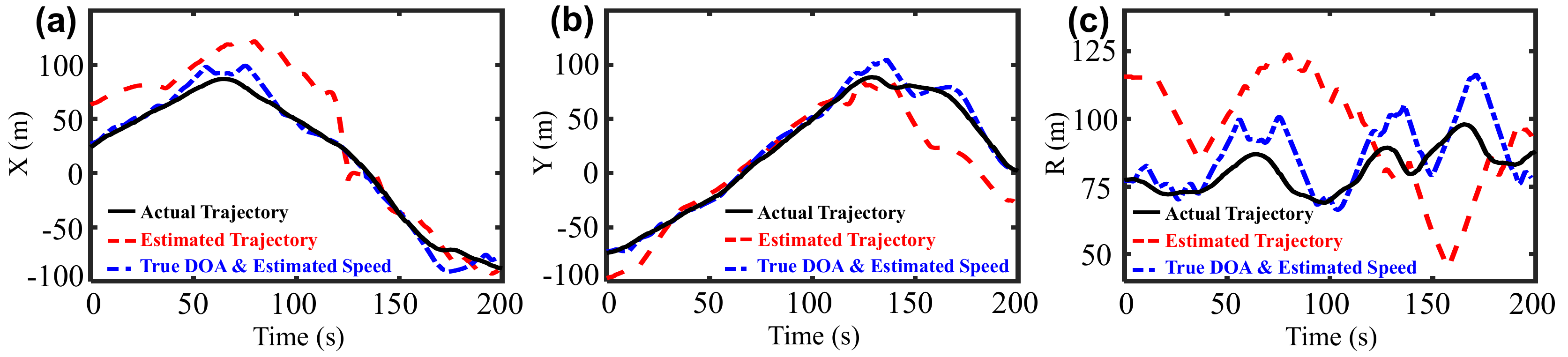}
	\caption{Temporal evolution of the estimated state variables compared with the actual trajectory. (a) along the X-coordinate, (b) along the Y-coordinate, and (c) the Range (R) as functions of time. The black, red, and blue curves represent the actual trajectory, the estimated trajectory using both estimated DOA and estimated speed (via the UKF), and the trajectory generated using true DOA combined with estimated speed, respectively.}
	\label{xyr}
\end{figure*}

To further elucidate the temporal evolution of the estimation errors, the X-coordinate, Y-coordinate, and range (R) as functions of time are presented in Fig.~\ref{xyr}. Consistent with the previous analysis, the blue curve (true DOA and estimated speed) closely follows the black curve in terms of X, Y, and R, thereby indicating the accuracy of the speed estimation and the validity of the model. However, it is worth noting that the primary errors of the blue curve are concentrated at the instants of UUV turning maneuvers, which is due to the non-smooth nature of the turning process that introduces numerical instability in the curvature radius calculation \(R = v \cdot dt / d\theta\). In contrast, the estimated trajectory (red curve) exhibits a generally correct trend but with significant numerical deviations from the actual trajectory. Notably, the X-coordinate of the red curve shows a high degree of agreement with the ground truth during the later phase, while the Y-coordinate demonstrates higher accuracy during the initial phase.

In summary, these observations suggest that the current tracking performance is primarily limited by the accuracy of the bearing estimation. Therefore, a more precise direction-of-arrival estimation method is required to further improve the trajectory tracking accuracy.

\section{Conclusions and Discussions}
\label{sec:conclusion}

In this work, a passive acoustic tracking framework for UUVs was presented, exploiting the high-frequency motor acoustic signature of the BLDC propulsion system which is not easy to suppress. The method has two main advantages: (i) an inter-element spacing satisfying the half-wavelength criterion to avoid spatial aliasing and grating lobes, and (ii) no requirement for the exact unshifted PWM switching frequency used in Doppler-based range-rate estimation, as sideband spacing is directly used for speed estimation which enhances the adaptability to unknown vehicles. 
The framework integrates SRP-PHAT based DOA estimation, sideband-based speed estimation, and a CV-CT model with the UKF for trajectory reconstruction. This method requires only two independent observables (bearing and speed) and avoids the reliance on Doppler shift measurements, thereby simplifying practical deployment.

Based on the field experiments, the tracking performance is primarily limited by the DOA estimation errors, while the sideband-based speed estimation proves to be highly reliable. Consequently, several limitations are acknowledged including the angular resolution constraints of the linear array, the unmodeled strong interference scenarios such as surface vessels in noisy harbor environments, the numerical instability of the CV-CT model during non-smooth turns, and the limited detection range due to high-frequency attenuation \cite{ainslie1998simplified}.

These limitations naturally guide the direction of future work. To mitigate the angular resolution and interference issues, more sophisticated array geometries (e.g., cross-shaped or circular arrays) could be considered \cite{tayem2008reply,mathews1994eigenstructure}. To extend the detection range, distributed detection strategies are worth exploring \cite{10.3389/fmars.2022.1019385}, trading spatial coverage for detection opportunities and prioritizing effective detection upon encounters over full trajectory tracking. Notably, the compact size of the proposed array makes the small-aperture, non-long-range positioning strategy particularly well-suited for UUV swarm operations, where relative positioning among multiple vehicles is essential. In such cooperative scenarios, since the switching frequencies of the participating UUVs are typically known in advance, the utilization of Doppler shift measurements becomes feasible, which may further improve the positioning accuracy. Furthermore, since the tonal signatures of BLDC motors and permanent-magnet synchronous motors (PMSMs) are ubiquitous in UUVs, an in-depth investigation of motor modeling and simulation is essential for understanding the underlying generation mechanisms and variations in sideband characteristics across different motor designs. Subsequent research should therefore emphasize the importance of motor modeling and simulation, as well as the study of acoustic propagation pathways under various environmental conditions \cite{wang2026Acoustic}, thereby enhancing the robustness of the framework in complex operational scenarios.

\textbf{Acknowledgments} 
Z. Gong thanks for the support from the National Natural Science Foundation of China (No. 24Z990200542 and No. 12504522), the Joint Training Fund Project of Hanjiang National Laboratory (No. LP2024004), the XIAOMI Foundation, the State Key Laboratory of Ocean Engineering (No. GKZD010091), and the Shanghai Jiao Tong University [2030 Initiative, AI for Engineering Initiative, and the startup funding (WH220401017, WH22040121)].



\renewcommand\refname{Reference}
\bibliography{main}        

\end{document}